\documentclass[%
 reprint,
 amsmath,amssymb,
 aps,
prb,
]{revtex4-2}
\usepackage{graphicx,amsmath,hyperref}
\usepackage{dcolumn}
\usepackage{bm}
\usepackage[mathlines]{lineno}
\usepackage{xcolor}
\usepackage{physics}
\usepackage{ulem}
\newcommand{\fla}[1]{\begin{flalign}#1\end{flalign}}

\def\YPOER{YPO$_{4}$:Er$^{3+}$}
\newcommand{\ER}{Er$^{3+}$}

\begin{document}

\preprint{APS/123-QED}

\title{Superfluorescence emission in a YPO\texorpdfstring{$_{4}$}{ }: Er\texorpdfstring{$^{3+}$}{ } single crystal at a telecommunication wavelength}

\author{K.I. Gerasimov}
\email{kigerasimov@mail.ru}
\author{M.M. Minnegaliev}%
\author{I.V. Brekotkin}
\affiliation{
 Kazan Quantum Center, Kazan National Research Technical University named after A.N. Tupolev - KAI, 10, K. Marx Str., Kazan 420111, Russian Federation}%
\author{M.N. Popova}
\affiliation{
 Institute of Spectroscopy, Russian Academy of Sciences,\\ 5, Fizicheskaya Str., Troitsk, Moscow 108840, Russian Federation}%
\author{M.C. Chou}
\affiliation{
Academy of Innovative Semiconductor and Sustanible Manufacturing, National Cheng Kung University. $\#$1, University Road, Tainan, 70101, Taiwan}
\author{S.A. Moiseev}
\affiliation{
 Kazan Quantum Center, Kazan National Research Technical University named after A.N. Tupolev - KAI, 10, K. Marx Str., Kazan 420111, Russian Federation}%



\date{\today}

\begin{abstract}
This work presents an investigation of superfluorescence of YPO$_{4}$:Er$^{3+}$ single crystal at temperatures of 3.5-18 K.
Strong telecom wavelength ($\sim$ 1.5 $\mu$m) superfluorescence emission at various wavelength of laser pumping was demonstrated.
Different modes of superfluorescence were observed for pulsed and continuous pumping.
The superfluorescence  demonstrated  ringing regime at pulsed pumping.
Dependencies of time delay, peak power, energy of all superfluorescence, temporal duration of pulse and their fluctuations from the energy of the pumping pulse were investigated and analyzed.
With continuous pumping, we found that superfluorescence can be transformed into Dicke laser generation. 
Two distinct emission regimes of superfluorescence have been established experimentally: a new oscillatory mode, arising under continuous pumping of an excited, superfluorescence atomic level, and an unusual giant-pulse formation mode, triggered by abrupt turn-off of that pumping.
The physical causes of this effect are discussed.
Theoretical and numerical studies  of superfluorescence 
were carried out and its main physical properties are  discussed.

\end{abstract}


\maketitle
\section{Introduction}

Dicke superradiance (SR) \cite{Dicke-1954-PR} is a well-known fundamental quantum effect of intense light emission by an atomic ensemble located in a small volume $< \lambda^{3}$ ($\lambda$ is the wavelength of emitted light), in which the cooperative coherent behavior of atoms is induced by spontaneous random emission of single photons by individual atoms.
The cooperative spontaneous emission of macroscopic atomic ensembles (with volume  $\gg\lambda^{3}$) is usually called superflorescence (SF) \cite{Rehler1971,1975-Bonifacio-PRA}.
These  variants of spontaneous coherent emission continue to attract great interest in various fields of science and technology, especially in laser physics, quantum optics, condensed matter physics, optoelectronics, and plasmonics.
There are a series of comprehensive reviews and monographs devoted to these phenomena \cite{1980-Andreev-UFN-En,1982-Gross-PhR, 1989-Zheleznyakov-UFN-EN,1990-Andreev-UFN-EN, 1992-Auzel-ChBook,2011-Garraway-PhTr,2016-Cong-JOSAB,2017-Kocharovsky-UFN-EN,2025-Tang-AEM}.
Interest in the study of SF is also associated with the possibility of creating a SR laser with an ultra-narrow linewidth \cite{Meiser2009,Meiser2010,Bohnet2012,Norcia2016,Norcia2018}, sources of entangled multiphoton states \cite{Afek2010,Raino2018},
implementation of SF based quantum memory protocols \cite{Walther2009,2023-Shabbir-PhS}.

For the appearance of Dicke SF, an ensemble of resonant atoms is preliminarily brought into an optically excited state.
The SF pulse is emitted after
a certain average delay time $\tau_{d}\sim \frac{1}{N} T_1$ ($T_1$ is a lifetime of excited level, $N$  is a number of atoms) significantly longer than the duration of the emission pulse $\tau_{W}$.
The characteristics of the SF depend radically on the phase relaxation (coherence) time $T_2$ since it must be greater than or of the order of $\tau_{d}$, or at least much greater than the characteristic time of dipole moments correlations \cite{1990-Andreev-UFN-EN, 1992-Auzel-ChBook}.
Rare-earth ions (REI) in inorganic crystals could be of particular 
interest because these ions can exhibit long phase relaxation times \cite{2010-Tittel-Moiseev-LPR,Guo2023,Zhou2023,Moiseev_UFN2025}. 

Studies of coherent optical phenomena in ensembles of REIs have been performed for various crystals \cite{Thiel2011, 2010-Tittel-Moiseev-LPR,Guo2023,Zhou2023,Moiseev_UFN2025}.
Here we would like to draw attention to the high potential of orthophosphates and  orthovanadates with tetragonal zircon structure doped with REI.
In particular, promising laser \cite{2007-Tolstik-APB, 2017-Yang-OME, 2018-Zhang-OE,2021-Che-JAC}, upconversion \cite{2000-Tsuboi-PRB, 2011-Moine-JofL, 2016-Kesavulu-JofL}, quantum memory \cite{2008-Riedmatten-Nature, 2012-Zhou-PRL, 2021-Liu-Nature} and photonic quantum technologies \cite{2018-Kindem-PRB} are being developed in such crystals.
Due to long coherence times, the presence of a sufficiently large number of emitters $N$ in a crystal with optical depth $\alpha L>$2 (where $\alpha$ is the absorption coefficient and $L$ is the sample length), and the ability to control the spectroscopic parameters of resonant REI transitions using external electric and magnetic fields \cite {2015-Goldner-Handbook,Guo2023,Popova-2019-PRB,2023-Gerasimov-OandS}, such crystals can be very prospective for  observation of SF effect, studies of its various physical properties  \cite{zuikov2000two,2002-Kalachev-LP,Auzel1988,Hubert1990,Chiossi2021,Braggio2020,2024-Hara-PRR} and different applications. 

Among the REI, erbium is of the greatest interest in these studies, since this ion has an excited metastable state corresponding to an optical transition at a telecommunication wavelength (1.5 $\mu$m).
This ion in a crystal can have narrow homogeneous ($\sim 1/T_2$) and inhomogeneous linewidths and relatively high dipole moment of resonant transitions \cite{Thiel2011,goldner2015rare,2017-Minnegaliev-QE,2018-Minnegaliev-LPL}.
The first observation of SF on  Er$^{3+}$ ions was reported for LiYF$_{4}$ crystal on the optical transition between states of the  $^{4}I_{11/2}$ and $^{4}I_{13/2}$ multiplets ($\sim$ 2.7 $\mu$m) \cite{Auzel1988,Hubert1990}.
Recently, two-color SF of LiYF$_{4}$:Er$^{3+}$ ($\sim$ 2.7 $\mu$m and 1.5 $\mu$m) was demonstrated \cite{Chiossi2021}, as well as telecom SF of Er$^{3+}$ in a Y$_{2}$SiO$_{5}$ crystal \cite{Braggio2020,2025-Minnegaliev-BRAS}. 
In the article \cite{2024-Hara-PRR}, periodic SF was observed in this crystal and its spectral and statistical properties were investigated.
We recently investigated in detail the properties of continuous-wave SR laser emission and the spectral characteristics of gain for the SF transition of Er$^{3+}$ in YPO$_4$  \cite{2026-Gerasimov-JETPL, 2026-Brekotkin-BulletinRAS}.
Of particular note is the recent work \cite{2026-Nature-Xie-Faraon}, which studied pulsed quasi-periodic superradiant lasing in YVO$_4$:$^{171}$Yb$^{3+}$, observed simultaneously in the optical and microwave ranges. 
The associated frequency comb exhibited a linewidth of 50 Hz at 3.4 GHz and 1 kHz in the optical range.

In this work, we present an experimental investigation of SF in a crystal YPO$_{4}$:Er$^{3+}$, in which where population inversion for the active optical SF transition was created by using relatively long (6-9 $\mu$s) and low-energy (0.23-0.81 $\mu$J) laser pulses or continuous-wave (CW) pumping.
All studies were implemented on a crystal with an unusually short ($\approx$ 0.32 mm) length.

By changing the parameters of laser pumping, we observed the appearance of various modes of SF generation, including ringing pulse generation and continuous cavityless laser generation, as well as the appearance of a giant SF  pulse after abrupt shutdown of continuous pumping. 
Our theoretical modeling using 3-level scheme of the atomic system allowed us to describe a number of basic patterns and parameters of SF generation.
A new mechanism of SF oscillations and long delay times after pumping is turned off is proposed. 
It is shown that SF can be observed at coherence times significantly shorter than the pump pulse duration.
In discussing the results obtained, conclusions are drawn about the prospects for further research and applications.

\section{Sample and experimental setup}

\begin{figure}
\centering
\includegraphics[width=\linewidth]{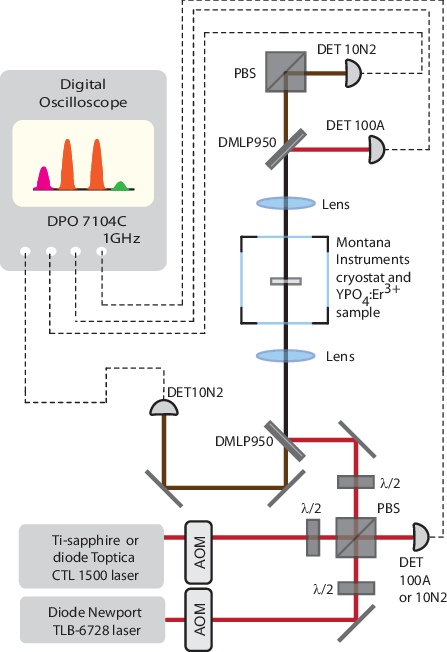}
\caption{Simplified scheme of experimental setup for low-temperature investigation of SF emission of \YPOER{}.
AOM is a double pass acousto-optic modulator (80 MHz); DET are Thorlabs detectors; PBS is a polarizing beam splitter; DMLP is a long-pass dichroic mirror. 
}
\label{Setup}
\end{figure}

\begin{figure}
\centering
\includegraphics[width=\linewidth]{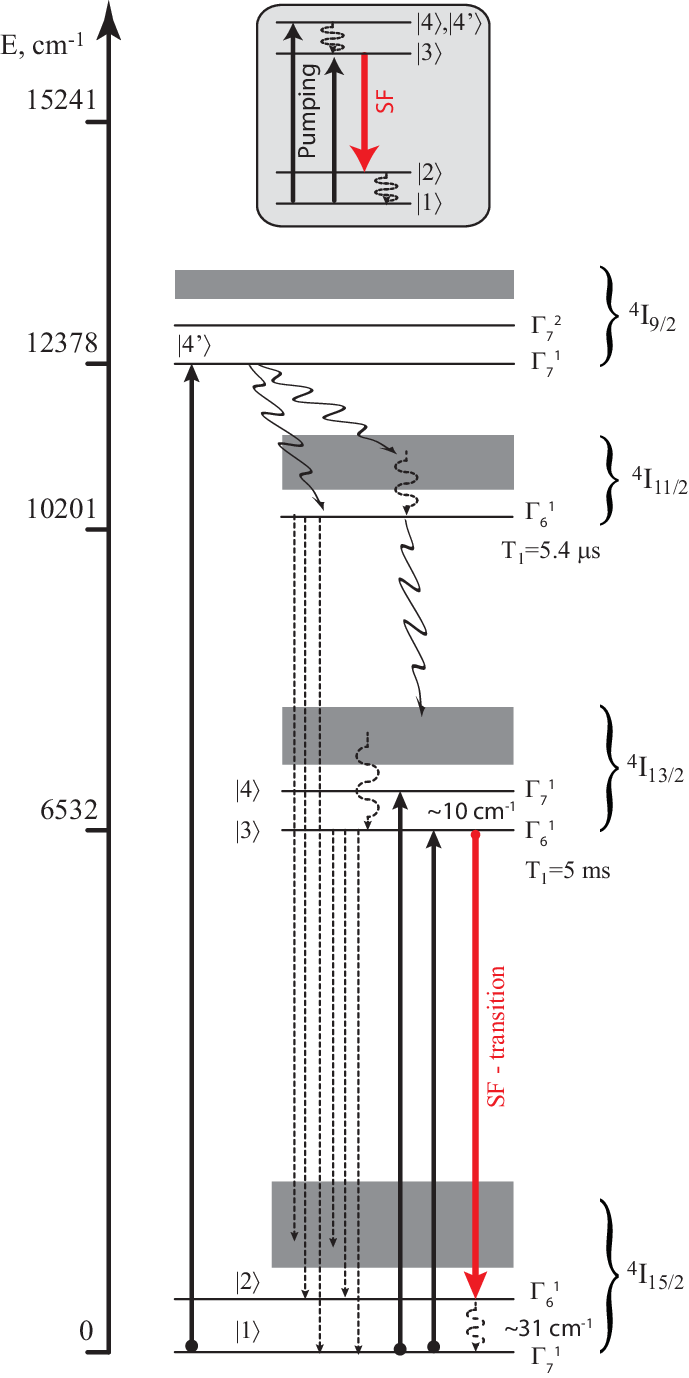}
\caption{Simplified energy levels scheme of Er$^{3+}$ in YPO$_{4}$.
Solid black arrows correspond to the transitions that were used to excite luminescence and SF emission.
Dashed black arrows indicate luminescence transitions that were observed at low power of pumping and were reported in our previous article \cite{Popova-2019-PRB}.
Wave-type arrows correspond to nonradiative transitions.
Solid bold red arrow shows SF transition investigated in this article.
An analogue in the form of a four-level diagram is shown in the inset.
}
\label{Levels}
\end{figure}

Method of crystal growth, luminescence and spectroscopic properties of \YPOER were described in our previous works \cite{Popova-2019-PRB,2023-Gerasimov-OandS}.
In this paper, we investigated SF 
of crystals with concentration 
of \ER ions of 0.2 at.$\%$.
This concentration corresponds to the Er ions density of $N_{Er} \sim 2.8 \cdot 10^{19} cm^{-3}$.
Experimental setup and energy levels scheme of Er$^{3+}$ are shown in Fig. \ref{Setup} and \ref{Levels}, respectively.

We used $^{4}I_{15/2}(\Gamma_{7}^{1})$ $\rightarrow$ $^{4}I_{9/2}(\Gamma_{7}^{1})$
($\lambda \sim$ 808 nm) or $^{4}I_{15/2}(\Gamma_{7}^{1})$ $\rightarrow$ $^{4}F_{13/2}(\Gamma_{6}^{1})$ ($\lambda \sim$ 1530.9 nm), $^{4}I_{15/2}(\Gamma_{7}^{1})$ $\rightarrow$ $^{4}F_{13/2}(\Gamma_{7}^{1})$ ($\lambda \sim$ 1528.5 nm) transitions for excitation of luminescence from $^{4}I_{13/2}(\Gamma_{6}^{1})$ state by using  Ti-sapphire (Technoscan) or Diode (Toptica) lasers and double pass acousto-optic modulator to form the pumping pulses.
Thus, quasi-four or three-level pumping schemes were used, see Fig.\ref{Levels} and top inset.
Ti-sapphire and Diode lasers had linewidth of 2 and 200 kHz, respectively, at  measurements time of 1 s and 50 $\mu$s. 
Diode Newport TLB-6728 laser (linewidth of 200 kHz) was also used for pumping when spectra of amplification were measured.

Part of the pump radiation was directed to the control detectors (Thorlabs, DET 100A/M, 350 - 1100 nm, 43 ns rise time; DET 10N2, 500 - 1700 nm, 5 ns rise time) by using a $\lambda$/2-wave plate and a polarizing beam splitter (PBS).
The detector signal was then recalculated into the power or energy of the radiation incident on the sample according to pre-measured calibration curves.

The propagation of the pump and SF beams are schematically shown in Fig.\ref{Setup} by red and brown lines, respectively.
A black line is used where both emissions are present.
The second $\lambda$/2-wave plate was used for control of the pump polarization that was parallel to the crystal axis $c$ for $^{4}I_{15/2}(\Gamma_{7}^{1})$ $\rightarrow$ $^{4}I_{9/2}(\Gamma_{7}^{1})$ pumping transition.
Absorption coefficient at this polarization orientation was maximal ($\alpha L$ $>$ 4).
Long-pass dichroic mirrors (Thorlabs, DMLP950, 950 nm Cut-On) were used to separate the pump and SF beams before and after the cryostat (Montana Instruments, 3.2-300 K).

The pump laser beam was focused to the sample with length of $L \approx$ 0.32 mm that correspond to time of photon flight $\tau = n\cdot L/$c $\sim$ 2 ps, where c is the speed of light, $n$ is a refractive index of the crystal.
The laser beam diameter (FWHM) was estimated as $\sim$ 30 $\mu$m, which is 10 times smaller than $L$, and corresponded to classical cylindrical shape of SF excitation and a Fresnel number of $\sim$ 1.2.
The second detector DET100A/M was used to control the level of unabsorbed pumping light.
The fast detectors DET10N2 (500 - 1700 nm, 5 ns rise time) measured forward and backward SF.
Signals of detectors were then recalculated into the power or energy of the SF radiation according to pre-measured calibration curves.

\begin{figure*}
\centering
\includegraphics
[scale=1]
{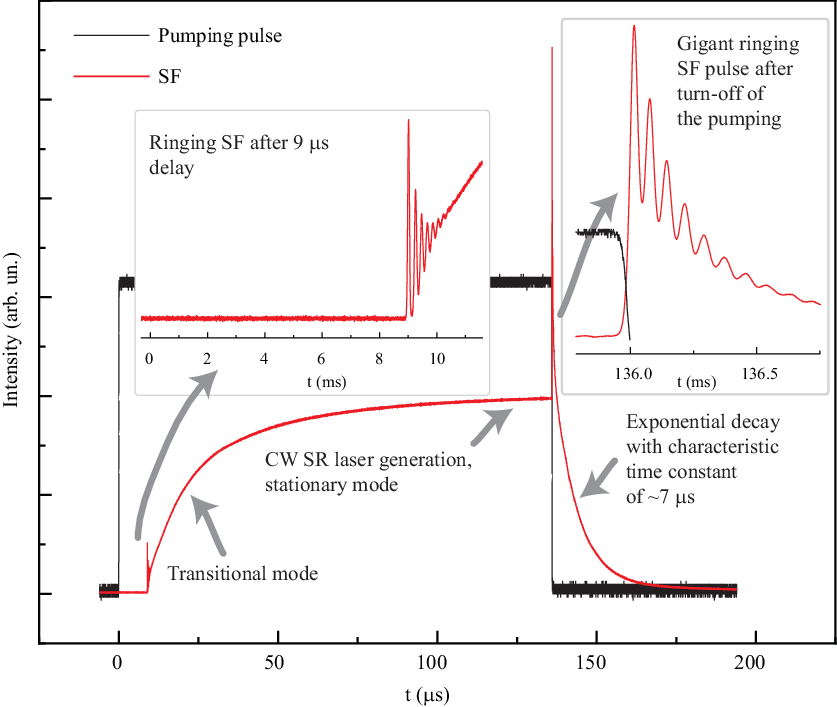}
\caption{SF dynamics of \YPOER, T = 4 K.
Black curve is a pumping pulse of $\sim$ 170 mW power.
Red curve is SF radiation at $^{4}I_{13/2}(\Gamma_{6}^{1})$ $\rightarrow$ $^{4}I_{15/2}(\Gamma_{6}^{1})$ transition.
}
\label{SFDynamics}
\end{figure*}

\section{Experimental results and discussion}
\subsection{Exitation at 808 nm}
The 808 nm pumped system can be considered as quasi-four-level, where there are many intermediate states between states $\ket{4'}$ and $\ket{3}$, see Fig.\ref{Levels}.
Spectra of luminescence and decay time $T_{1}$ = 5 ms of the $^{4}I_{13/2}(\Gamma_{6}^{1})$ state were described previously in \cite{Popova-2019-PRB}.
In this work, we also measured $T_{1}$ = 5.4 $\mu$s of the $^{4}I_{11/2}(\Gamma_{6}^{1})$ state.
These measurements were performed at low pumping pulse energy ($\ll$ 0.23 $\mu$J).
Luminescence from the $^{4}I_{11/2}(\Gamma_{6}^{1})$ state was approximately 2-3 orders of magnitude weaker than that from the $^{4}I_{13/2}(\Gamma_{6}^{1})$ state.
With an increase of the pumping pulse intensity and reaching the threshold value ($\sim$0.23 $\mu$J for $^{4}I_{15/2}(\Gamma_{7}^{1})$ $\rightarrow$ $^{4}I_{9/2}(\Gamma_{7}^{1})$ pumping transition), the luminescence from $^{4}I_{13/2}(\Gamma_{6}^{1})$ state to states of the $^{4}I_{15/2}$ multiplet transformed into a ringing SF pulse with the frequency of $^{4}I_{13/2}(\Gamma_{6}^{1})$ $\rightarrow$ $^{4}I_{15/2}(\Gamma_{6}^{1})$ ($\ket{3}$ $\rightarrow$ $\ket{2}$) transition (see Fig. \ref{Levels} and inset), which was controlled using a monochromator.
SF emission was strongly polarized perpendicular to the crystal axis.

General form of various SF modes is shown in Fig. \ref{SFDynamics}.
After switching on the pumping and the delay time $\tau_{d}$, the value of which depends on the pump intensity, a series of SF pulses appears.
Further, if the pumping remains on, a transient regime is observed with a monotonic increase in the SR of laser generation, which, after a time of about 100 $\mu$s, passes into stationary continuous generation.
This regime was investigated in detail in a recent study \cite{2026-Gerasimov-JETPL}.
An abrupt switch-off of pumping leads to the emission of a series of gigantic SF pulses (the intensity of these pulses is approximately an order of magnitude higher than at time $\tau_{d}$) and then to a rapid ($\tau$ $\sim$ 7 $\mu$s) exponential decay of the SF.
The latter fact indicates that, in the stationary mode of laser generation, energy accumulates in the erbium ion system, and upon exiting the stationary mode, it is instantaneously released in the form of intense SF pulses.
It is interesting to note that the observed phenomenon is an optical analogue of the Johann Gottlob Leidenfrost effect of boiling liquid on a superheated surface, described in 1756 \cite{1966-Leidenfrost-IJHMT} (a sharp increase in the formation of vapour from a boiling liquid after the heating is turned off, or the sliding of liquid droplets on a hot surface and their rapid boiling away when the heating is turned off).
The occurrence of afterpulses can be explained by a simple model.
In the steady-state generation mode, the population of level $\ket{2}$ (see the inset of Fig. \ref{Levels}) has a finite non-zero value, and the population inversion between states $\ket{3}$ and $\ket{2}$ is slightly above the threshold of laser SR generation.
When the pump is turned off, the population inversion $\ket{3}$-$\ket{2}$ becomes below the threshold, generation stops, level $\ket{2}$ is rapidly emptying, while level $\ket{3}$ remains heavily populated and the ideal conditions for the formation of SF pulses are created.

\begin{figure}
\centering
\includegraphics[width=\linewidth]{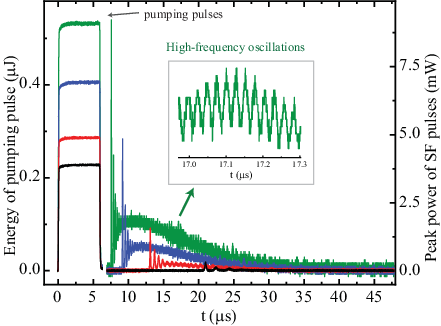}
\caption{SF of Er$^{3+}$ in YPO$_{4}$ at various pumping pulse power levels. 
}
\label{AllView}
\end{figure}

\begin{figure}
\includegraphics[width=\linewidth]
{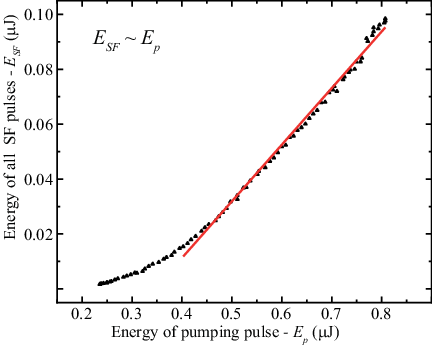}
\caption{Averaged energy of all SF pulses (time diapason of 7.5-45 $\mu$s and sum of forward and backward directions of SF) of Er$^{3+}$ in YPO$_{4}$ at various pumping pulse energies.
Red solid curve is approximation with function $E_{SF}$=0.206$E_p$-0.071 in the $E_p$ region of 0.4-0.8 $\mu$J.} 
\label{Energy}
\end{figure}

Next, we investigated the characteristics of the SF under pulsed excitation.
With an increase in the pump pulse intensity, not only the intensity of the SF pulses increases, but also their number; the pulses begin to overlap each other, forming a background with a small frequency modulation due to the incomplete overlap of the pulses.
An example of SF at several values of excitation energy is shown in Fig. \ref{AllView}.
By varying the amplitude of a rectangular pump pulse with a duration of 6 $\mu$s, we recorded the following SF parameters averaged over 100 measurements: $\tau_{d}$; $P_{peak}$ - peak power of the first SF pulse and its duration $\tau_W$ according to the FWHM level.
The quantum nature of the initial stage of the occurrence of SF leads to the presence of fluctuations of the previously listed parameters from measurement to measurement, so we also recorded their standard deviations, which are shown in the graphs in the form of a bars.
In addition, the dependence of the average energy of the all SF emission (sum of the energy in the forward and backward directions) was measured (see Fig. \ref{Energy}).
All parameters were measured by using digital oscilloscope DPO7104C and its mathematical functions.

It should be noted that the parameters of SF pulses and their fluctuations were identical both in the forward and backward directions of SF propagation.
The temperature range in which SF pulses were observed was 3.5-18 K.
The results obtained at temperature of 3.5 K are presented in this paper. 

The averaged energy of all SF pulses demonstrated linear dependence on the energy of the pumping pulse.
The $E_{SF} \simeq 0.206\cdot E_{p} - 0.071$ approximation function is shown in Fig. \ref{Energy} as a red curve, where $E_{SF}$ and $E_{p}$ are energies of SF and pumping in $\mu$J, respectively.
The approximation was performed for the range of $E_{p}$ from 0.4 to 0.8 $\mu$J.
The reason for the nonlinear dependence of the SF energy on the pump energy below 0.4 $\mu$J requires more detailed studies.
Approximately 0.1 $\mu$J is emitted in the SF at the maximum $E_{p} \sim 0.8 \mu$J, which corresponds to a quantum efficiency of $\sim$ 24$\%$ when the ratio ($\sim$1.9) between the pump and SF energies is taken into account.

\begin{figure}
\centering
\includegraphics[width=\linewidth]{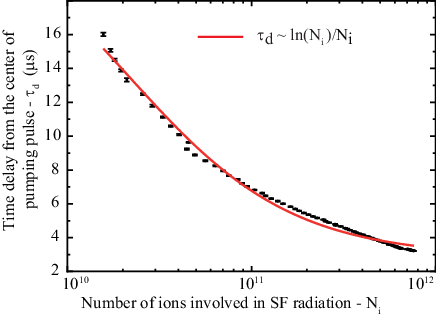}
\caption{Dependence of the averaged delay time ($\tau_{d}$) of the first SF pulse on the number of ions involved in SF radiation ($N_{i}$), see text.
Red solid curve is approximation with function $\tau_d$=2.9+1.8$ \cdot$10$^{10}ln(N_i+2.2\cdot10^{10})/(N_i+2.1\cdot10^{10})$.
The bars indicate the standard deviations, not the statistical errors.
}
\label{Delay}
\end{figure}

Next, we used experimental values of $E_{SF}$  to recalculate $E_{SF}$ to the number of ions that emitted SF pulses and identified this number with E$_p$.
The dependence of averaged delay time ($\tau_{d}$) of the first SF pulse on the recalculated number of ions involved in SF radiation ($N_{i}$) is shown in Fig. \ref{Delay}.
The bars represent standard deviations of small fluctuations of $\tau_{d}$, which decrease with increasing of $N_{i}$.
The experimental delay time according to the theory presented in \cite{1975-Bonifacio-PRA-1,1975-Bonifacio-PRA} was found to be proportional to $\text{ln}(N_i)$/$N_{i}$  with not very good accuracy.
The red curve Fig. \ref{Delay} shows this dependence.

\begin{figure}
\centering
\includegraphics[width=\linewidth]{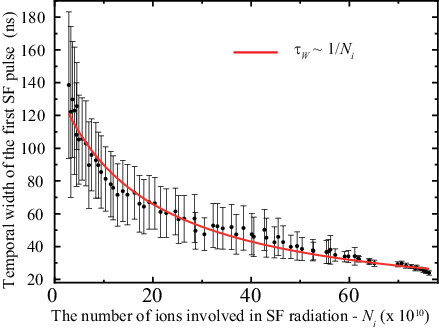}
\caption{Dependence of averaged temporal width $\tau_W$ (black points) of the first SF pulse on the number of ions involved in SF radiation ($N_{i}$).
The bars indicate the standard deviations, not the statistical errors.}
\label{Width}
\end{figure}

Averaged temporal width (FWHM) of the first SF pulse ($\tau_{W}$) decreased with $N_{i}$ increasing (see Fig. \ref{Width}).
This dependence is described as $\tau_{W} \sim 1/N_{i}$, the red curve is a fit function $\tau_{W} = 2.5\cdot10^{13}/(1.8\cdot10^{11}+N_{i})$.
The fluctuations of $\tau_{W}$ are high at low pumping power (decrease are comparable to the pulse duration) and also decrease with $N_{i}$ increasing.

\begin{figure}[h]
\centering
\includegraphics[width=\linewidth]{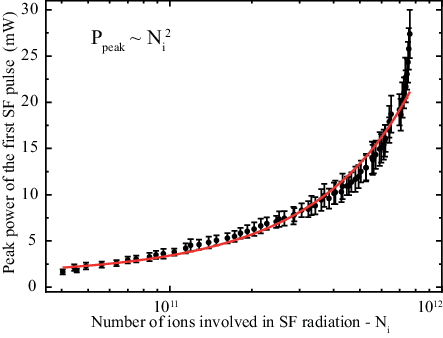}
\caption{Dependencies of averaged peak power (black points) of the first SF pulse at the forward direction and its fluctuations on the number of ions involved in SF radiation ($N_{i}$).
Red solid curve is approximation with the function $P_{peak}$=1.3+2.1$\cdot 10^{-11}\cdot N_i$+6.9$\cdot$10$^{-24}\cdot N_{i}^2$.
The bars indicate the standard deviations, not the statistical errors.
}
\label{PeakPower}
\end{figure}

Peak power of the first SF pulse and its fluctuations increase as $N_{i}$ increases, see Fig. \ref{PeakPower}.
The dependence of peak power on the number of ions can be approximately described by $N_{i}^2$ function, but there is a significant linear contribution at low ion numbers.
This dependence is shown by the red line in Fig. \ref{PeakPower}.

On the one hand, the obtained dependencies demonstrate all the features of the well-known ringing SF (quadratic dependence of the peak power and inversely proportional dependence of the pulse width on the number of ions, see Fig. \ref{Width}, \ref{PeakPower}). 
At the same time, some questions still remain.
The SF is characterized by the following ratio: $\tau_d \ll$ $T_{2}$ $\leq$ $T_1$. 
In our experiments, $\tau_d$ reaches large values (up to 16 $\mu$s), but in the system used, $T_{2}$ cannot reach such values because it is limited by the short $T_{1}$ of state $\ket{2}$ ($<$ 50-200 ns), which is the typical for crystals with REI.
What is the reason for such long $\tau_d$?
Apparently, the same question applies to work \cite{Chiossi2021}.
This raises the question about the mechanism of the occurrence of SF oscillations.
To clarify these issues, studies were carried out with different laser pumping regimes between the levels of $^4$I$_{15/2}$ and $^4$I$_{13/2}$ multiplets, and numerical simulations of SF processes were performed, see next sections.

\subsection{Excitation at 1500 nm} 
\begin{figure}
\centering
\includegraphics[width=\linewidth]{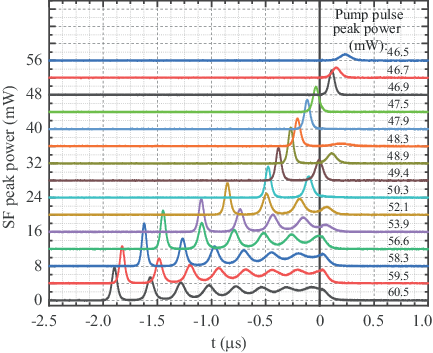}
\caption{
The dynamics of the SF pulses on the $\ket{2}\leftrightarrow\ket{3}$ transition are shown for different powers of a $10~\mu\mathrm{s}$ pump pulse applied to the $\ket{1}\leftrightarrow\ket{3}$ transition. 
The time origin, $t=0$, is synchronized with the end of the pump pulse. The curves are vertically offset for clarity.
}
\label{SF_3lvl}
\end{figure}

Two types of experiments were carried out, using two pumping wavelengths (1530.9 nm, 1528.5 nm) from the ground state to the two lower levels of the multiplet $^4$I$_{13/2}$, see Fig.\ref{Levels}. 
That is, either a three-level ($\ket{1}-\ket{3}-\ket{2}$) or a four-level ($\ket{1}-\ket{4}-\ket{3}-\ket{2}$) scheme was used.
In the three-level scheme, either only one SF pulse was observed almost immediately after the pumping was turned off (0-200 ns, relative to the pumping turn-off front, the three top graphs in the Fig. \ref{SF_3lvl}), or when the pumping intensity increased, a series of SF pulses was observed, but inside the pumping pulse, see Fig. \ref{SF_3lvl}.

\begin{figure}
	\centering
		\includegraphics[width=\linewidth]{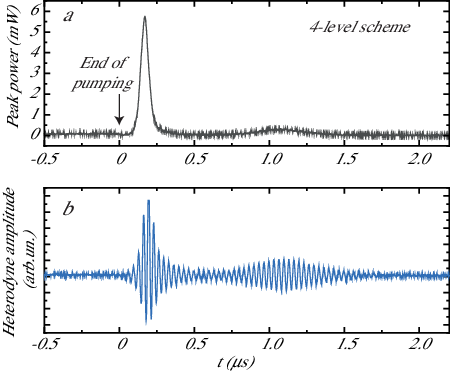}
	\caption{a) The dynamics of the SF pulses on the $\ket{2}\leftrightarrow\ket{3}$ transition are shown for 47.74 mW power of a $10~\mu\mathrm{s}$ pump pulse applied to the $\ket{1}\leftrightarrow\ket{4}$ transition. 
    The time origin, $t=0$, is synchronized with the end of the pump pulse. 
    b) Heterodyne detection of pulses. 
    The absence of a phase jump demonstrates that the second pulse is a consequence of the first.
	}
	\label{SF_4lvl}
\end{figure}

In the four-level scheme, 1-3 SF pulses were observed after the pumping was turned off.
As the pumping intensity increased, a series of SF pulses were observed within the pumping pulse and only 1 or 2 afterpulses.
The delay in the occurrence of afterpulses varied within wider limits (0-1200 ns).
Two pulses for a 4-level scheme are shown in Fig.\ref{SF_4lvl}a.
More detailed information was obtained by means of heterodyne detection (Fig. \ref{SF_4lvl}b). 
The SF signal was mixed  with a local oscillator at a beamsplitter, the frequency of which differed  from the center frequency of the SF pulses by approximately 5.22 MHz.
The beat signal reveals no phase discontinuity between the pulses.
The first pulse does not decay completely: atomic polariation and emission persist owing to the continuous replenishment of the population of level $\ket{3}$ from level $\ket{4}$, see Fig. \ref{SF_4lvl}b. 
Consequently, a substantial initial polarization is preserved, which facilitates the formation of the second SF pulse.
Owing to this initial polarization, a lower population in level $\ket{3}$ is required to generate the second pulse than to generate the first one. 
As a result, the second SF pulse exhibits a lower intensity and a longer duration.

The two experiments differ only in that the four-level scheme includes a delay associated with the $\ket{4}-\ket{3}$ transition and an additional population reservoir, namely by the excited state $\ket{4}$.
The fourth level has a lifetime of a few hundred nanoseconds and continues to deplete after the first SF signal is emitted, thereby increasing the population of the third level.
This results in generation of additional 1-2 weaker SF pulses.
When pumped at 808 nm, an intermediate state ($^4$I$_{11/2}$) with a relatively long lifetime (5.4 $\mu$s) exists, which, as seen in the previous section, significantly changes the shape and regime of SF emission. 
In this case, multiple SF pulses are generated, and the delay times are comparable to the lifetime of this intermediate state (see Fig. \ref{AllView}).

Thus three systems were considered: a three-level system without an additional population reservoir, a four-level system with a short-lived population reservoir, and a quasi-four-level system with a long-lived population reservoir.
Analysis of the properties of these three systems suggests that the long delay times are due to the presence of an additional population reservoir, while the oscillations of the SF are due to the repumping of the state $\ket{3}$ population from the reservoir or from quasi-continuous pumping and the complex dynamics of multilevel systems.

\subsection{Amplification spectra}
\begin{figure}
	\centering
		\includegraphics[width=\linewidth]{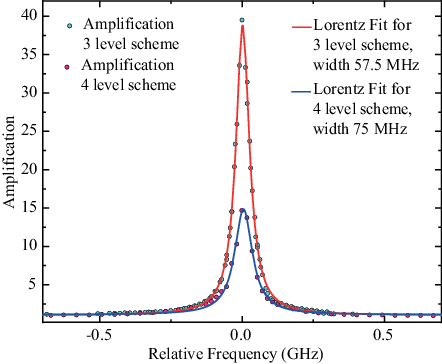}
	\caption{Amplification spectra at the $\ket{2}-\ket{3}$ transition under pumping at the $\ket{1}-\ket{3}$ transition (blue circles) and at the $\ket{1}-\ket{4}$ transition (pink circles). 
    The Lorentz approximation is shown by solid red and blue lines for the 3- and 4-level schemes, respectively.
    }
	\label{Amplification}
\end{figure}

Amplification spectra on the $\ket{2}\leftrightarrow\ket{3}$ transition were measured using two diode lasers. 
One of them, with a linewidth of $\sim$200 kHz and a pulse duration of $9\mu$s, generated a population inversion. 
The second, low-intensity laser, was used to measure the amplification spectrum by scanning its wavelength. 
A weak probe pulse resonant with the SF transition experienced amplification due to the population inversion induced by the pump. 
By varying the probe detuning, amplification spectra were obtained for both three- and four-level schemes (Fig.\ref{Amplification}).

\begin{figure}
	\centering
		\includegraphics[width=\linewidth]{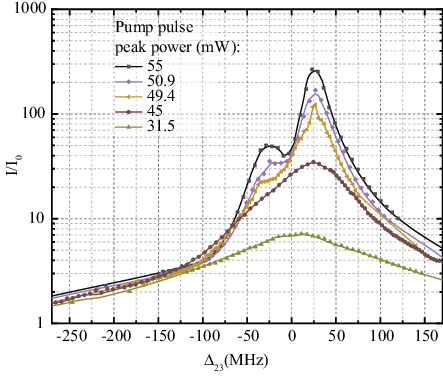}
	\caption{
    Amplification spectrum of the probe pulse on the $\ket{2}-\ket{3}$ transition ($\Delta_{23}$ is the frequency detuning of the probe pulse on the transition) in the tree-level system for various pump pulse intensities acting on the $\ket{1}-\ket{3}$ transition. When the pump power exceeds the threshold value of 45 mW (brown curve), a characteristic dip appears in the spectral profile.
    }
	\label{Amp_Specs_gap}
\end{figure}

The measurements showed that the amplification spectrum depends strongly on the pump power. 
As long as the pump power remains below the threshold, no SF pulses appear, and the amplification profile retains its usual shape. 
Above the threshold, a dip with a width of approximately 30 MHz emerges in the spectrum (Fig. \ref{Amp_Specs_gap}). 
Within this spectral interval, the excited-state population is depleted by SF emission, and the amplification is weakening. 
Thus, the onset of SF-pulse emission manifests itself directly in the amplification spectrum.

The measured spectral profile contains information about three convolved contributions:
\begin{enumerate}
\item The excitation spectrum, determined by the phase-relaxation time of the pump transition $\ket{1}\leftrightarrow\ket{3}$ (or $\ket{1}\leftrightarrow\ket{4}$), and hence by the homogeneous linewidth of this transition. For $T_2\sim 50$ ns, this contribution is approximately 6 MHz. 
The laser linewidth ($\sim$200 kHz) can be considered negligible in the present case.
\item The homogeneous linewidth of the SF transition.
\item The degree of correlation between the inhomogeneous broadenings of the pump and SF transitions. 
Measuring this parameter is a nontrivial task in itself; see, e.g., Ref.\cite{Segur2026}.
\end{enumerate}

\begin{figure}
\centering
\includegraphics[width=\linewidth]{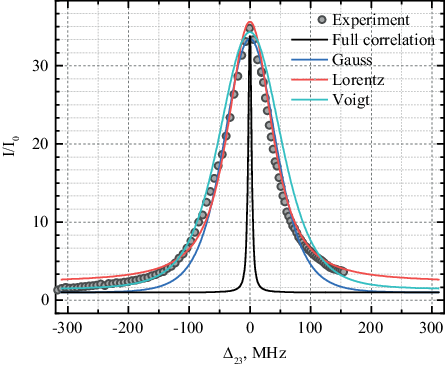}
\caption{
Amplification spectra $(I/I_0)$. Black dots represent the centered experimental data measured at a pump power of 45 mW. Colored curves show the results of numerical simulations: the black curve corresponds to the linewidth of the  atomic transition of the laser pumping, which has a narrower homogeneous broadening.
While the blue, red and turquoise curves are the spectra obtained using Gaussian, Lorentzian and Voigt correlation functions, respectively.
}
\label{Amp_Spec_Correlation}
\end{figure}

The amplification spectrum at the SF transition $\ket{2}-\ket{3}$ was studied in Ref. \cite{2026-Brekotkin-BulletinRAS} by solving the Maxwell–Bloch equations for long narrowband laser pumping and taking into account the properties of the inhomogeneous broadenings of the $\ket{1}-\ket{3}$ and 
$\ket{2}-\ket{3}$ transitions.
It was shown that the experimentally observed amplification spectrum is mainly determined by rather strong spectral correlations of the inhomogeneous broadenings of the $\ket{1}-\ket{3}$ and $\ket{2}-\ket{3}$ transitions, which significantly exceed their linewidths.
Numerical simulations using Gaussian, Lorentzian, and Voigt correlation profiles showed that the experimental amplification spectrum can be described by either a Lorentzian or a Voigt correlation profile (Fig. \ref{Amp_Spec_Correlation}).
The asymmetry of the spectral profile requires further study.

Thus, the measured amplification spectrum provides information about the degree of correlation between the inhomogeneous broadenings of the pump and SF transitions. The strong correlation between these broadenings is probably one of the factors facilitating the emergence of SF \cite{2026-Brekotkin-BulletinRAS}.

\section{Theoretical and numerical studies of SF pulses}

We study the SF observed in the crystal under consideration  by solving Maxwell-Bloch equations.
First, we derive the reduced semiclassical system of equations, taking into account that SF pulses are emitted in two opposite directions (see Appendix A).
In this case, the emitted fields propagating in opposite directions interfere, producing a spatial population grating in the system of resonant atoms.

Moreover, due to the strong nonlinear behavior of resonant atoms, several population gratings with spatial periods $\Lambda_n=\lambda/(2n)$ can be excited
\cite{1982-Gross-PhR}, see also \cite{moiseev1995transient,moiseev2005generation,arkhipov2021}. 
In the general, population inversion on the atomic transition $\ket{2}\leftrightarrow \ket{3}$ $w(z,t)$ takes the form:

\fla
{
w(z,t) &= \rho_{33}(z,t) - \rho_{22}(z,t)=
\\ \nonumber
&= w_0(z,t) + \sum_{n=1} w_{n}(z,t) \cos(2nkz),
}
where  $\rho_{mm}(z,t)$ is the probability of finding an atom at position $z$ in state $\ket{m}$ at the moment of time $t$, and $w_{n}(z,t)$ is the amplitude of $n$th atomic inversion grating.

To simplify the calculations, we assume that the system of atoms are prepared in an approximately uniformly excited state  throughout the medium, with no population gratings present.
We also consider a homogeneously broadened resonant transition of atomic ensemble by taking into account experimental data demonstrating a comparable spectral width of SF pulse and homogeneous broadening of the SF atomic transition.
To describe the system dynamics with allowance for the population gratings, we derived a set of Maxwell--Bloch equations for a three-level atomic medium interacting with counterpropagating fields along the $z$-axis (see Appendices A and B). 
Here, the subscripts $f$ and $b$ denote the forward and backward propagation directions, respectively. 
Introducing the dimensionless time $\tau = t/\tau_R$ and coordinate $\xi = z/L$, where $\tau_R$ is the characteristic SF time and $L$ is the sample length along the $z$-axis, the equations for the spatially averaged populations ($\rho_{22}^0, \rho_{33}^0$) and the population gratings ($\rho_{22}^{2k}, \rho_{33}^{2k}$) take the form:

\fla{
\frac{\partial {\rho}^0_{33}}{\partial \tau } &= -\left(A_{f}R_{f} + A_{b}R_{b}\right),
\label{rho^0_33}
\\
\frac{\partial {\rho}^0_{22}}{\partial \tau } &= -g_{11}{\rho }_{22}^0 + \left(A_{f}R_{f} + A_{b}R_{b}\right),
\label{rho^0_22}
\\
\frac{\partial {\rho }_{33}^{2k}}{\partial \tau } &= -\frac{1}{2}\left(A_{f}R_{b} + A_{b}R_{f}\right),
\label{rho^2k_33}
\\
\frac{\partial {\rho }_{22}^{2k}}{\partial \tau } &= -g_{11}{\rho }_{22}^{2k} + \frac{1}{2}\left(A_{f}R_{b} + A_{b}R_{f}\right).
\label{rho^2k_22}
}
Here, the spatial gratings of the populations are defined as $\rho_{ii}^{2nk}(\xi,\tau) = \frac{2}{\lambda}\int_{\xi-\lambda/2L}^{\xi+\lambda/2L} \rho_{ii}(\xi',\tau) \cos(2nkL\xi')\, d\xi'$ ($n = 0, 1, 2, \dots$), and $g_{11} = \tau_R/T_1^{2\rightarrow 1}$ is the decay rate of the transition $\ket{2} \rightarrow \ket{1}$, where $T_1^{2\rightarrow 1}$ is the corresponding lifetime.
The propagation of the light fields and the evolution of the atomic polarization (coherence) waves are governed by the coupled equations:
\noindent
\fla{
\frac{\partial A_{f/b}}{\partial \xi} &= \pm R_{f/b},
\label{A_f_b}
\\
\frac{\partial R_{f/b}}{\partial \tau } &= -g_{2}R_{f/b} + \frac{1}{2}A_{f/b} w_0 + \frac{1}{4}A_{b/f}w_1 + r_{sp}{\rho }_{33}^0,
\label{R_f_b}
}
where $A_{f/b} = \frac{d\tau_R}{\hbar}E_{f/b}$ are the dimensionless electric field amplitudes ($d$ being the transition dipole moment), $R_{f/b}$ are the slowly varying polarization amplitudes, $w_0 = \rho_{33}^{0} - \rho_{22}^{0}$ is the average population inversion, and $w_1 = \rho_{33}^{2k} - \rho_{22}^{2k}$ is the inversion grating amplitude.
The parameter $g_{2} = \tau_R/T_2$ accounts for the phase relaxation of the $\ket{2}\leftrightarrow\ket{3}$ transition with dephasing time $T_2$, and $r_{sp}$ is the coherence trigger rate associated with spontaneous emission on the same transition \cite{2026-Hare-PhysRevA}.

\begin{figure}
\centering
\includegraphics[width=\linewidth]{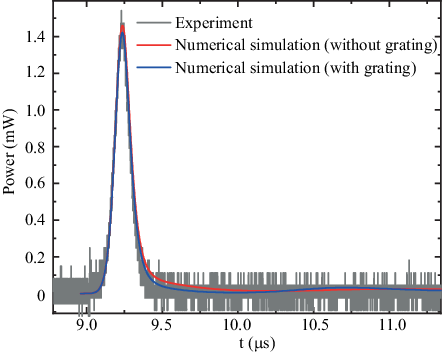}
\caption{
The outcomes of numerical simulations are presented under the following parameters: $\tau_R$=0.42 ns, $\rho_{33}^0 \approx $ 0.12, $T_2$=100 ns, $T_1^{2\rightarrow1}=600$ ns, $N_i=5.8 \cdot 10^{10}$, $r_{sp}\sim10^{-6}$ .
Experimental findings are denoted in gray, while the blue and red curves correspond to numerical computations with and without the inclusion of the population grating, respectively.
}
\label{SF_3lvl_1pulse}
\end{figure}

To derive Eqs.(\ref{rho^0_33})-(\ref{R_f_b}) and simulate the experimental results, we make several approximations.
(a) Since no SF pulses were detected during the pumping process, we assume that the pump serves only to populate level $\ket{3}$ without producing SF emission. 
The pumping stage is therefore omitted from the dynamical equations and replaced by the initial condition
$\rho_{33}^{0}(\xi,\tau=0)=\rho_0$, specified at the end of the pumping stage. 
Here and below, the time $\tau$ is measured from the delay time $t_{\mathrm{del}}$ time after which SF-pulse formation begins.
To simplify the theoretical analysis, we considered the population distribution to be uniform. This assumption can be partly justified by the experimentally verified symmetry between the SF radiation propagating in opposite directions.
(b) The other initial conditions used in the numerical calculations are
: $\rho_{22}(\xi, \tau=0) = \rho_{33}^{2k}(\xi, \tau=0)=\rho_{22}^{2k}(\xi, \tau=0)= R_{f,b}(\xi, \tau=0) = A_{f,b}(\xi, \tau=0) = 0$. 
It is important to note that the phase relaxation time $T_2$ for the transition $\ket{3}\rightarrow\ket{2}$ is limited by the lifetime of state $\ket{2}$ and is unlikely to exceed $\sim 200$ ns, which is significantly shorter than the duration of the pump pulse ($10$ $\mu$s).
Therefore, any macroscopic polarization induced during pumping decays before the SF pulse develops, fully justifying $R_{f,b}(\xi, 0) = 0$.
(c) The photon transit time through the medium ($\sim 2$~ps) is much shorter than the SF-pulse duration ($\sim 10$-$100$~ns). Consequently, the retarded time $t-nz/c$ can be approximated by $t$ (Appendix A).
(d) The broadening of the optical transition $\ket{3}\leftrightarrow\ket{2}$ is mainly homogeneous due to the short lifetime of level $\ket{2}$ and inhomogeneous broadening can be neglected;
(e) The forward and backward waves enter the sample from its left and right ends, respectively. Accordingly, we impose the boundary conditions $A_f(\xi=0,\tau)=A_b(\xi=1,\tau)=0$.

\begin{figure}
\centering
\includegraphics[width=\linewidth]{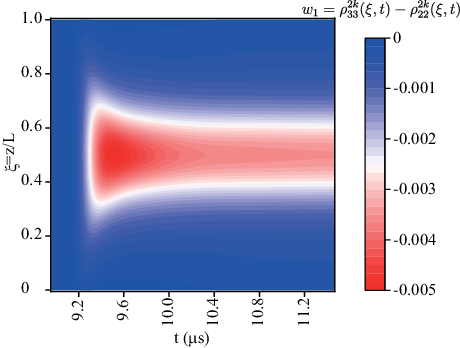}
\caption{
The map shows the population grating amplitude as a function of the dimensionless coordinate $\xi=x/L$ (vertical axis) and time $t$ (horizontal axis).
}
\label{SF_3lvl_grating}
\end{figure}

The outcomes of the numerical simulation employing the prediction and correction method are presentd in Fig.\ref{SF_3lvl_1pulse}.
By fitting the numerical model to the experimental data, we found a set of parameters that reproduces the SF pulse observed after pumping.
The fitting procedure yields an estimated relaxation times $T_1 \sim 600$ ns for the $\ket{2}$ state
and $T_2^{3\rightarrow2} \sim 100$ ns for the $\ket{3}\rightarrow\ket{2}$ transition. 
These parameters and their characteristic timescale are difficult to measure directly in experiments. 
The relatively large value of $T_1$ can be attributed to the low density of phonon modes in the crystal that are resonant with the SF transition energy.
A numerical analysis of the characteristic formation of a SF pulse in the optically dense medium under study is presented in Appendix C.

We found that including the population grating has only a minor effect on the pulse shape under the experimental conditions considered (see Fig.\ref{SF_3lvl_1pulse}). 
This is primarily due to the relatively small amplitude of the population grating on the $\ket{3}$ level at the time of formation of the first pulse. 
Moreover, the SF signal was detected at the output of the medium, where the grating remained small throughout the evolution. 
According to our calculations, the population grating reaches its maximum amplitude at the center of the medium (Fig.\ref{SF_3lvl_grating}). 
This behavior may be attributed to the equivalence of the forward and backward fields, as established experimentally.
Furthermore, the weak effect of the population grating on the SF dynamics is due to the single-pulse regime. As can be seen in Fig.\ref{SF_3lvl_grating}, the amplitude of the population grating reaches its maximum some time after the SF pulse and then decays due to $T_1^{2\rightarrow 1}$ relaxation. Therefore, in this case, the population grating can be neglected in the calculations; in the multi-pulse or steady-state regime of SF, however, a persistent population grating could significantly affect the pulse dynamics.
It is noteworthy that the results obtained from the population grating analysis agree with the data reported in the cited study \cite{2017-Kocharovsky-UFN-EN}.

\section{Discussion and conclusion}
Bright telecom wavelength ($\sim$1.5 $\mu$m) SF emission at various pumping schemes and wavelength were demonstrated in the crystal YPO$_{4}$:Er$^{3+}$.
Several temporal SF modes were observed during long-term pumping.
These modes included spontaneous generation of ringing SF pulses
after a time delay, SF laser generation, and an analogue of the Leidenfrost effect of boiling liquid when the pump is suddenly turned off.
The latter appeared in the generation of giant pulse immediately after the pumping was switched off.
Dependencies of time delay, peak power, temporal width of SF pulse and theirs fluctuations on the energy of pumping pulse were investigated.

We note that in our experiment, narrow-band laser pumping was used at the  atomic transition $^4I_{15/2}(\Gamma_7^1)\rightarrow ^4F_{9/2}(\Gamma_7^1)$, and the observed emission of SF pulses occurred at the transition $^4I_{13/2}\Gamma_6^1)\rightarrow$$^4I_{15/2}(\Gamma_6^1)$ with a strongly different frequency. 
This fact indicates the presence of a strong correlation of inhomogeneous broadenings at these optical transitions, otherwise the appearance of superradiance would be suppressed. 
We have also experimentally demonstrated strong correlations in the inhomogeneous broadening during superfluorescence (SF) in three- and four-level schemes (pumping at $^4I_{15/2}(\Gamma_7^1)\rightarrow ^4F_{13/2}(\Gamma_6^1)$ or $^4I_{15/2}(\Gamma_7^1)\rightarrow ^4F_{13/2}(\Gamma_7^1)$).
The physical nature of such a strong spectral correlation will require a detailed theoretical study. 
When the pump power exceeds a threshold value, a dip appears in the SF transition gain spectrum, indicating that not all inverted ions participate in the generation of the SF pulse.

A theoretical analysis of the experiment within a three-level model of atomic transitions allowed us to describe the main features of the SF dynamics and to estimate the kinetic parameters of the atomic system. 
In particular, numerical calculations enabled us to estimate the relaxation times $T_1^{(2\rightarrow1)}$ and $T_2^{(3\rightarrow 2)}$, which are difficult to measure directly.
We found that the emission of SF pulses is accompanied by the formation of a population grating in the central region of the crystal. 
Although this grating has only a minor effect on the formation of an individual SF pulse, it can significantly affect the emission of a large number of SF pulses, which deserves a separate study.

A deeper understanding of the observed various properties of SF in  crystals doped by REIs could be a subject of further experimental and theoretical studies, development of theoretical concepts about the processes of self-organization of  coherent state in a system of REIs.
Here, it seems promising to use the long coherence time of REI ensembles at several quantum transitions and the ability to control them by external laser and stationary fields.
These investigations of different SF modes in REI doped crystals will allow to obtain unique information on the new properties of coherent interaction of light with multiatomic systems. 
The objective of further numerical studies of the SF process may be to refine the existing model of macroscopic coherence formation and its revival in the system of REIs in the modes of multiple SF emission and under conditions of prolonged pumping.
This model is likely to provide a more accurate description of the width of the first SF peak, as well as further   pulses observed in experiments with higher pump intensity.

Future work will focus on two main directions:
(a) investigating the formation of multiple SF pulses during pumping in a three-level system. This will require extending the current model to account for the spatial nonuniformity of the population of level $\ket{3}$;
(b) performing a numerical study of a four-level system by introducing level $\ket{4}$ or $\ket{4'}$ and the corresponding relaxation processes. In particular, it will be important to investigate the possibility of cascade SF \cite{Chiossi2021} involving the transitions $^{4}I_{11/2}\rightarrow{}^{4}I_{13/2}$ and $^{4}I_{13/2}\rightarrow{}^{4}I_{15/2}$, as well as its effect on the dynamics of the observed pulses.

We believe that a more perfect control of the coherent dynamics of SF emission in crystals with REIs will be important for creation of quantum devices such as narrow-band resonator-free lasers, ultra-narrow line SR laser generation inside a resonator, preparation of entangled multiphoton states, multiatomic quantum memories, including the implementation of new photon-echo quantum memory protocols \cite{ma2021elimination,moiseev2025optical} and stable superradiant frequency combs \cite{2026-Nature-Xie-Faraon}.
Finally, the observed SF in a short-length material makes it possible to think about creating SF devices integrated into an optical chip, for example, on-chip SF amplifier or laser. 

\section*{Declaration of competing interest}
\addcontentsline{toc}{section}{Declaration of competing interest}
The authors declare that they have no known competing financial interests or personal relationships that could have appeared to influence the work reported in this paper.

\section*{Data availability}
\addcontentsline{toc}{section}{Data availability}
Data will be made available on request.

\section*{Acknowledgement}
\addcontentsline{toc}{section}{Acknowledgement}
This research was supported by the Ministry of Science and Higher Education of the Russian Federation (Reg. No. NIOKTR 125012300688-6)

\section*{Appendix A: Maxwell-Bloch equations for two waves traveling in opposite directions}

In this section, we sequentially derive the Maxwell-Bloch equations used to study the dynamics of the superradiance process in a three-level system.
We obtain the equations of motion using the following Hamiltonian of the system:
\begin{equation}
    \begin{gathered}
        \hat H = \hat H_a + \hat H_{field}^{f}+\hat H_{field}^{b}+\hat V_{fb},
    \end{gathered}
\end{equation}
where $\hat H_a$ is the 
Hamiltonian of the two-level system consisting of levels $\ket{3}$ and $\ket{2}$, the $\hat H_{field}^{f}$ ($\hat H_{field}^{b}$) is Hamiltonian of the light field for a forward- (backward-) propagating wave and $V_{ab}$ is the Hamiltonian of the interaction between atoms and the field. In the following notation, the indices $f$ and $b$ represent the forward and backward directions along the $z$-axis, respectively.

Neglecting the inhomogeneous broadening, the Hamiltonian of the atomic system $H_a$ takes the form:
\begin{equation}
    \begin{gathered}
        \hat H_a = \sum_{m}\hbar\omega_0\hat\sigma_{3}^m,
    \end{gathered}
\end{equation}
where $\hat \sigma_{1}^m,\hat\sigma_{2}^m,\hat\sigma_{3}^m$ are the standard set of Pauli matrices related to the transition $\ket{3} \rightarrow \ket{2}$ with frequency $\omega_0$ of the $m$-th atom.

The Hamiltonians $\hat H_{field}^{f}$ and $\hat H_{field}^{b}$ for light modes propagating in the forward and backward directions along the $z$-axis, respectively, are \cite{2009-Jung-Tsung-PhysRevA,moiseev2010temporal}:
\begin{equation}
    \begin{gathered}
        \hat H_{field}^{f}=\hbar\int dz \hat a^{\dagger}_f(z)(\omega_0 \hat a_f(z) - iv_g \frac{\partial}{\partial z} \hat a_f(z)),
        \\
        \hat H_{field}^{b}=\hbar\int dz \hat a^{\dagger}_b(z)(\omega_0 \hat a_b(z) + iv_g \frac{\partial}{\partial z}\hat a_b(z)),
    \end{gathered}
\end{equation}
where $v_g=c/n$ is the light velocity in the media and $\hat a_{f,b}(z)$ $(\hat a_{f,b}^{\dagger}(z))$ is the bosonic annihilation (creation) operator for the light mode in the coordinate $z$. The operators $\hat a_{f}(z),\hat a_{f}^{\dagger}(z),\hat a_{b}(z),\hat a_{b}^{\dagger}(z)$ are related by the following commutation relations:
\fla{
\left[\hat a_{i}(z),\hat a_{j}^{\dagger}(z')\right]=&\delta(z-z')\delta_{ij},
\\
\left[\hat a_{i}(z),\hat a_{j}(z')\right]=&0,
}
where the indices $i$ and $j$ take the values $f$ or $b$.

The electric field of the light mode is expressed as follows using bosonic operators:
\fla{
\nonumber
\mathbf{E}_f(z) = &i \mathbf{e} E_0 {{\hat a}_{f}}({z},t){e^{ik{z}}} + h.c.,
\\
\mathbf{E}_b(z) = &i \mathbf{e} E_0 {{\hat a}_{b}}({z},t){e^{ik{z}}} + h.c.,
}
where $\mathbf{e}$ is a polarization vector of the light field, $k=n\omega/c$ is a wave vector, $E_0 = \left(\frac{\hbar\omega_0}{2 \epsilon \epsilon_0 S}\right)^{\frac{1}{2}}$, $S$ is the cross-section of the light beam, $\hbar$ is reduced Planck's constant, $\epsilon$ and $\epsilon_0$ are the electric permittivity of medium and vacuum, respectively.

The Hamiltonian $\hat V_{fb}$ of the interaction of the forward and backward waves with atoms in the Tavis-Jaynes-Cummings-type
model \cite{1968-Tavis-PhysRev} is as follows:
    \fla{
        \hat V_{fb} = & - \frac{1}{2}\hbar\sum_j \Omega (\mathbf{r}^j) \hat \sigma^{j}_{-} \cdot 
        \\
        &\cdot \left( \hat{a}^{\dagger}_f(z_j)e^{-ikz_j} + \hat{a}^{\dagger}_b(z_j)e^{ikz_j} \right)  +h.c.,
        }
    where $\hat \sigma^j_{\pm}=\frac{1}{2}\left(\hat \sigma^j_{1}\pm\hat \sigma^j_{2}\right)$ are the isospin flip operators for $j$-th atom, $\Omega (\mathbf{r}^j)$ is the interaction constant between the $j$-th atom and the light field. The constant $\Omega (\mathbf{r}^j)$ is related to the light field strength $E_0$ and the dipole moment of the $j$-th atom $\mathbf{d}^j$ as $\Omega (\mathbf{r}^j)=E_0\langle\mathbf{d}^j \cdot \mathbf{e}\rangle/\hbar$.

We introduce slowly varying operators:
\fla{
        \hat{\tilde{\sigma}}_+^j(t)=&e^{- i\omega_0t}\hat \sigma_{+}^j(t),
        \\
        \hat{\tilde{\sigma}}_-^j(t)=&e^{ i\omega_0t}\hat \sigma_{-}^j(t),
        \\
        \hat a_{f,0} (z,t)=&e^{i\omega_0t}\hat a_{f}(z,t),
        \\
        \hat a_{b,0} (z,t)=&e^{i\omega_0t}\hat a_{b}(z,t).
}
To simplify the calculations, we introduce new variables $z'=z$, $t_f'=t-z/v_g$ and $t_b'=t+z/v_g$. In these variables, the Heisenberg equations for field operators $\hat a_{f}$ and $\hat a_{b}$ assume the following form:

\fla{
{v_g}\frac{\partial }{{\partial z'}}{{\hat a}_{f,0}}(z',t_f) =& \frac{i}{2}\Omega\sum\limits_j   {{e^{ - ik{z'_j}}}\hat{\tilde{\sigma}} _ - ^j\delta (z' - {z_j})},
\label{a_f}
\\
- {v_g}\frac{\partial }{{\partial z'}}{{\hat a}_{b,0}}(z',t_b) = &\frac{i}{2}\Omega\sum\limits_j  {{e^{ik{z'_j}}}\hat{\tilde{\sigma}} _ - ^j\delta (z' - {z_j})}.
\label{a_b}
}

Within the scope of the experiment under consideration, the light field traverses the entire length of the crystal (2 ps) in a time significantly shorter than the characteristic time of the SF process (10–100 ns). 
Consequently, for retarded times $t_f'$ and $t_b'$, the following assumption holds ($|z/v_g|\ll t$): $t_f'\approx t_b'\approx t$. 
In this scenario, taking into account the relaxation effects, the Heisenberg equations for the populations $\hat P_{22}$ and $\hat P_{33}$ of levels $\ket{2}$ and $\ket{3}$, respectively, and for $\hat{\tilde{\sigma}}_\pm^j(t)$ are as follows:

\fla{
\nonumber
\frac{{\partial \hat{\tilde{\sigma}} _ - ^j}}{{\partial t}} = &-\frac{\hat{\tilde{\sigma}} _ - ^j}{T_2} - \frac{i}{2}\Omega ({{\bf{r}}^j_ \bot }) \cdot
\\
&\cdot \left( {{{\hat a}_{f,0}}({z'_j},t){e^{ik{z'_j}}} + {{\hat a}_{b,0}}({z'_j},t){e^{ - ik{z'_j}}}} \right)\hat \sigma _3^j,
\label{sigma_-}
\\\nonumber
\frac{{\partial \hat{\tilde{\sigma}} _ + ^j}}{{\partial t}} =& -\frac{ \hat{\tilde{\sigma}} _ + ^j}{T_2} +\frac{i}{2}\Omega (\mathbf{r}^j)\cdot
\\
&\cdot \left( {\hat a_{f,0}^\dagger ({z'_j},t){e^{ - ik{z'_j}}} + \hat a_{b,0}^\dagger ({z'_j},t){e^{ik{z'_j}}}} \right)\hat \sigma _3^j,
\label{sigma_+}
\\\nonumber
\frac{{\partial P_{33}^j}}{{\partial t}} =& - \frac{i}{2}\Omega ({{\bf{r}}_ \bot }) \cdot
\\\nonumber
&\cdot [ ( {\hat a_{f,0}^\dagger ({z'_j},t){e^{ - ik{z'_j}}} + \hat a_{b,0}^\dagger ({z'_j},t){e^{ik{z'_j}}}} )\sigma _ - ^j -
\\
&- ( {{\hat a}_{f,0}}({z'_j},t){e^{ik{z'_j}}} + {{\hat a}_{b,0}}({z'_j},t){e^{ - ik{z'_j}}} )\sigma _ + ^j ],
\label{P_j_33}
\\\nonumber
\frac{{\partial P_{22}^j}}{{\partial t}} = &-\frac{P_{22}^j}{T_{1}} + \frac{i}{2}\Omega (\mathbf{r}^j) \cdot
\\\nonumber
&\cdot [ ( {\hat a_{f,0}^\dagger ({z'_j},t){e^{ - ik{z'_j}}} + \hat a_{b,0}^\dagger ({z'_j},t){e^{ik{z'_j}}}} )\sigma _ - ^j -
\\
&- ( {{\hat a}_{f,0}}({z'_j},t){e^{ik{z'_j}}} + {{\hat a}_{b,0}}({z'_j},t){e^{ - ik{z'_j}}} )\sigma _ + ^j ],
\label{P_j_22}
}
where  $T_{1}$ is the rate of relaxation from level $\ket{2}$ to level $\ket{1}$ and $T_2$ is the phase relaxation time.

\section*{Appendix B: Grating of atomic inversion}

To analyze the population grating distribution, we introduce dimensionless field operators $A_f^\pm$ and $A_b^\pm$, which correspond to forward and backward waves:
\fla
{
A_{f,b}^ - (z',t) = & - i \tau_R\Omega ({{\bf{r}}}){{\hat a}_{f,b,0}}(z',t),
\label{A_fb_m}
\\
A_{f,b}^ + (z',t) =& i \tau_R \Omega ({{\bf{r}}})\hat a_{f,b,0}^\dagger (z',t),
\label{A_fb_p}
}
where $\tau_R$  is a characteristic time for the SF process, defined by the expression  $\tau_R= \frac{2}{\Omega^2({{\bf{r}}})}\frac{v_g}{N}$ and $N$ is the number of atoms in the ensemble involved in the SF process.

Analogously, the polarization operators $R_f ^ \pm$ and $R_b ^ \pm$ are introduced for forward and backward waves by averaging the operators $\sigma_{+}^j(t)$ and $\sigma_{-}^j(t)$ over the entire length of the sample taking into account the corresponding wave vector:
\fla
{
R_f ^ {\pm} = & \frac{L}{N} \sum\limits_j {{e^{ - ik{z'_j}}}\tilde \sigma _{\pm} ^j\delta (z' - {z'_j})},
\label{R_f_pm}
\\
R_b^ {\pm} = & \frac{L}{N} \sum\limits_j {{e^{ik{z'_j}}}\tilde \sigma _ {\pm} ^j\delta (z' - {z'_j})}.
\label{R_b_pm}
}

Substituting eqs. (\ref{A_fb_m})-(\ref{R_b_pm}) into (\ref{a_f}) and (\ref{a_b}), we obtain the following form of equations for the dynamics of the light field:
\fla{
\frac{\partial}{\partial\xi} A_{f}^{\pm}(\xi,\tau) =& R_{f}^{\pm}(\xi,\tau),
\label{A_f_pm_the_end}
\\
\frac{\partial}{\partial\xi} A_{b}^{\pm}(\xi,\tau) =& - R_{b}^{\pm}(\xi,\tau),
\label{A_b_pm_the_end}
}
where $\tau=t/\tau_R$ and $\xi=z'/L$ are dimensionless variables.

By calculating the derivatives of $R_{f,b} ^ {\pm}$, applying expressions (\ref{sigma_-}) and (\ref{sigma_+}), and retaining the terms corresponding to second‑order population gratings, we arrive at:
\fla{
\nonumber
\frac{{\partial }}{{\partial \tau}}R_{f,b}^ \pm  = & - g_2 R_{f,b}^ \pm  +
\\
&+ \frac{1}{2}A_{f,b}^ \pm w_0(\xi,\tau) + \frac{1}{4}A_{f,b}^ \pm w_1(\xi,\tau),
\label{R_fb_pm_the_end}
}
where $g_2=\frac{\tau_R}{T_2}$, $w_0(\xi,\tau)=\rho_{33}^0(\xi,\tau)-\rho_{22}^0(\xi,\tau)$ and $w_1(\xi,\tau)=\rho_{33}^{2k}(\xi,\tau)-\rho_{22}^{2k}(\xi,\tau)$ are amplitudes of averaged inversion and atomic inversion grating, respectively, and populations gratings with spatial period $\Lambda_n=\lambda/(2n)$ of $\ket{i}$ level $\rho_{ii}^{2kn}(\xi,\tau)$ is defined by the following expression:
\fla{
\rho_{ii}^{2nk}(\xi,\tau) =  \frac{L}{N} \sum\limits_j {P_{ii}^j\cos{(2nkz_j)}\delta (z - {z_j})}.
\label{rho_ii_2nk}
}
By replacing summation with integration and choosing the origin of coordinates in the middle of the crystal, one can obtain the following approximate expression for the n-th-order of population grating:
\fla{
\rho_{ii}^{2nk}(\xi,\tau)\approx\frac{2}{\lambda}\int_{\xi-\lambda/2L}^{\xi+\lambda/2L} \rho_{ii}^{0}(\xi',\tau) \cos(2nkL\xi')\, d\xi'.
}
By employing the expressions (\ref{P_j_33}), (\ref{P_j_22}), and (\ref{rho_ii_2nk}), we derive the following equations that close the system:

\fla{
\nonumber
\frac{\partial {\rho}^0_{33}}{\partial \tau } = &-\frac{1}{2}(A^+_{f}R^-_{f} + A^-_{f} R^+_{f} +
\\
&+ A^+_{b}R^-_{b}+ A^-_{b}R^+_{b}),
\label{rho^0_33_Appendix}
\\ \nonumber
\frac{\partial {\rho}^0_{22}}{\partial \tau } = &-g_{11}{\rho }_{22}^0 + \frac{1}{2}(A^+_{f}R^-_{f} + A^-_{f} R^+_{f} +
\\
&+ A^+_{b}R^-_{b}+ A^-_{b}R^+_{b}),
\label{rho^0_22_Appendix}
\\\nonumber
\frac{\partial {\rho }_{33}^{2k}}{\partial \tau } = &-\frac{1}{4}(A^+_{f}R^-_{b} + A^-_{f} R^+_{b} +
\\
&+ A^+_{b}R^-_{f}+ A^-_{b}R^+_{f}),
\label{rho^2k_33_Appendix}
\\\nonumber
\frac{\partial {\rho }_{22}^{2k}}{\partial \tau } = &-g_{11}{\rho }_{22}^{2k}  +\frac{1}{4}(A^+_{f}R^-_{b} + A^-_{f} R^+_{b} +
\\
&+ A^+_{b}R^-_{f}+ A^-_{b}R^+_{f}),
\label{rho^2k_22_Appendix}
}
where $g_{11}=\tau_R/T_1$.

Assuming the initial conditions for the system of equations (\ref{A_b_pm_the_end})-(\ref{R_fb_pm_the_end}),(\ref{rho^0_33_Appendix})-(\ref{rho^2k_22_Appendix}) are real and considering that the equations do not account for inhomogeneous broadening, we can, without loss of generality, transit to real quantities ($A_{f,b}^{\pm} \rightarrow A_{f,b}\in\mathbb{R}$; $R_{f,b}^{\pm} \rightarrow R_{f,b}\in\mathbb{R}$) to simplify the calculations. Consequently, the system of equations will assume the following form:
\fla{
\frac{\partial A_{f/b}}{\partial \xi} = &\pm R_{f/b},
\label{A_fb_real_Appendix}
\\
\frac{\partial R_{f/b}}{\partial \tau } = &-g_{2}R_{f/b} +  \frac{1}{2}A_{f/b} w_0 +
\\
& + \frac{1}{4}A_{b/f}w_1 + r_{sp}{\rho }_{33}^0,
\label{R_fb_real_Appendix}
\\
\frac{\partial {\rho}^0_{33}}{\partial \tau } = &-\left(A_{f}R_{f} + A_{b}R_{b}\right),
\label{rho_33^0_end_Appendix}
\\
\frac{\partial {\rho}^0_{22}}{\partial \tau } =& -g_{11}{\rho }_{22}^0 + \left(A_{f}R_{f} + A_{b}R_{b}\right),
\label{rho_22^0_end_Appendix}
\\
\frac{\partial {\rho }_{33}^{2k}}{\partial \tau } = &-\frac{1}{2}\left(A_{f}R_{b} + A_{b}R_{f}\right),
\label{rho_33^2k_end_Appendix}
\\
\frac{\partial {\rho }_{22}^{2k}}{\partial \tau } = &-g_{11}{\rho }_{22}^{2k} + \frac{1}{2}\left(A_{f}R_{b} + A_{b}R_{f}\right).
\label{rho_22^2k_end_Appendix}
}
To model the emergence of seed coherence originating from spontaneous emission at level $\ket{3}$, a phenomenological term $r_{sp}{\rho }_{33}^0$ is introduced in equation (\ref{R_fb_real_Appendix}). The coefficient $r_{sp}$ is associated with the well-known Einstein coefficient.

\section*{Appendix C: Extra results of numerical simulations}

Equations (\ref{A_fb_real_Appendix})–(\ref{rho_33^2k_end_Appendix}) were solved numerically by the predictor–corrector method for the given initial and boundary conditions: 
\begin{enumerate}
    \item $A_f(\xi=0,\tau)=A_b(\xi=1,\tau)=0$;
    
    \item $\rho_{33}^{0}(\xi,\tau=0)=\rho_0$;
    
    \item $\rho_{22}(\xi, \tau=0) = \rho_{33}^{2k}(\xi, \tau=0)=\rho_{22}^{2k}(\xi, \tau=0)= R_{f,b}(\xi, \tau=0) = A_{f,b}(\xi, \tau=0) = 0.$
    
\end{enumerate}

\begin{figure}[htbp]
\centering    \includegraphics[width=\linewidth] {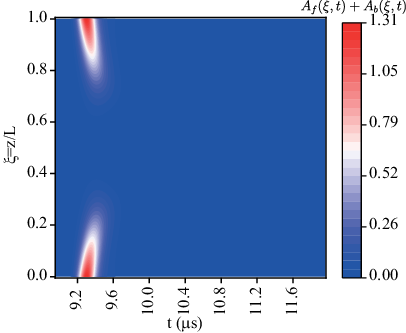}
\caption{The map illustrates the dependence of the field amplitude for forward and backward waves $A_f(\xi,t)+A_b(\xi,t)$ on the dimensionless coordinate $\xi = z/L$ (vertical axis) and time $t$ (horizontal axis) within the temporal range encompassing the generation and relaxation of the SF pulse. }
\label{heat-map_A_f}
\end{figure}

\begin{figure}[htbp]
\centering    \includegraphics[width=\linewidth] {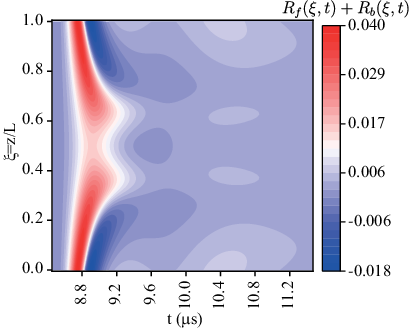}
\caption{The map of the polarization ($R_f(\xi,t)+R_b(\xi,t)$):
The heat map illustrates the dependence of the polarization for forward $R_f$ and and backward $R_b$ waves on the dimensionless coordinate $\xi = z/L$ (vertical axis) and time $t$ (horizontal axis) within the temporal range encompassing the generation and relaxation of the SF pulse. 
}
\label{heat-map_R_f}
\end{figure}

The model parameters —$\tau_R$=0.42 ns, $\rho_{33}^0 \approx $ 0.12, $T_2$=100 ns, $T_1^{2\rightarrow1}=600$ ns, $N_i=5.8 \cdot 10^{10}$, $r_{sp}\sim10^{-6}$, — were chosen to ensure quantitative agreement with the experimentally observed SF pulse. The main results of the numerical simulation are presented in the main text (Fig. \ref{SF_3lvl_1pulse} and Fig. \ref{SF_3lvl_grating}); in addition, the spatiotemporal dynamics of the field and the medium polarization were examined (see Figs \ref{heat-map_A_f}-\ref{heat-map_R_f}).

Figures (\ref{heat-map_A_f}) and (\ref{heat-map_R_f}) show the spatial distributions of the dimensionless field amplitude 
$A_f$ and the polarization 
$R_f$ (for the forward and backward waves). 
These maps provide a qualitative picture of the development of the process inside the medium, where the main amplification of SF pulses occurs near the boundaries of the medium.
As seen in Fig. (\ref{heat-map_A_f}), slight reabsorption of the tail of the generated SF pulse is observed at the boundary of the medium, as is typical for optically dense media.
Using the data shown in Fig. \ref{heat-map_A_f}, the main part of the article provides a graph in Fig. \ref{SF_3lvl_1pulse} for the behavior of the SF pulse at the boundary of the medium.
The behavior of polarization, depicted in Fig. \ref{heat-map_R_f}, also shows that there is a strong change in polarization which gets opposite sign near the boundaries of the medium, also demonstrating reabsorption of the generated SF pulse.
Inside the medium, the polarization is maintained for a longer time after the SF pulse generation.

\begin{figure}[htbp]
\centering    \includegraphics[width=\linewidth] {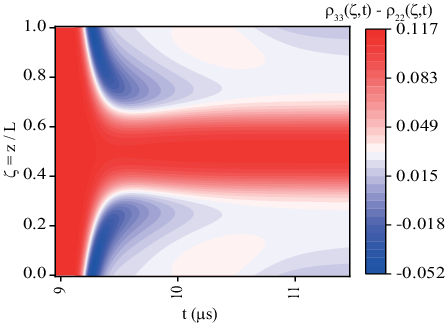}
\caption{The map of the population inversion ($\rho_{33}(\xi,t)-\rho_{22}(\xi,t)$):
The map illustrates the dependence of the population inversion $\rho_{33}(\xi,t)-\rho_{22}(\xi,t)$ on the dimensionless coordinate $\xi = z/L$ (vertical axis) and time $t$ (horizontal axis) within the temporal range encompassing the generation and relaxation of the SF pulse. 
}
\label{heat-map_Z}
\end{figure}

The spatio-temporal dynamics of  the population inversion at the working transition is shown in Fig. \ref{heat-map_Z}.
Here, one can see that the main energy is drawn by SF signal from the boundary regions of the media and remains in the central part for quite a long time.  
However, the retained fraction of excited atoms is no longer sufficient to generate a new SF pulse.




\bibliographystyle{model1-num-names}
\bibliography{bib}
\end{document}